\documentclass[aps,reprint,amsmath,amssymb,nofootinbib,floatfix]{revtex4-2}
\usepackage{tikz}
\usetikzlibrary{plotmarks,arrows.meta}
\usepackage[hidelinks]{hyperref}
\definecolor{horiz}{RGB}{32,91,148}
\definecolor{vert}{RGB}{0,116,102}
\definecolor{road}{RGB}{174,76,25}
\newcommand{\B}{\mathrm B}
\newcommand{\p}{\mathrm P}
\newcommand{\T}{^{\mathsf T}}
\tikzset{iv/.style={circle,fill=black!80,inner sep=1.6pt},pair/.style={draw,rectangle,rounded corners=.7pt,fill=white,inner sep=1.6pt,font=\scriptsize},spin/.style={circle,draw,fill=white,inner sep=1.8pt,font=\scriptsize},he/.style={draw=horiz,thick},ve/.style={draw=vert,thick}}
\newcommand{\ii}{\sqrt{-1}}
\newcommand{\HH}{\widehat H}
\newcommand{\JJ}{\widehat J}
\begin{document}
\lefthyphenmin=2\relax
\righthyphenmin=3\relax
\title{Integrable Edge Models with Tree-Structured Spin Spaces}
\author{Kohei Motegi}
\email{kmoteg0@kaiyodai.ac.jp}
\affiliation{Faculty of Marine Technology, Tokyo University of Marine Science and Technology, 2--1--6 Etchujima, Koto-ku, Tokyo 135-8533, Japan}
\date{December 17, 2026}
\begin{abstract}
We introduce a class of integrable edge models on the square lattice. The spin at each vertex takes values in a set associated with a finite tree. We give explicit Boltzmann weights and show that they satisfy the star--triangle relation. For the resulting quantum spin chains, we calculate the leading high-temperature coefficient of the thermal Drude weight. After normalizing the Hamiltonians to have the same energy variance per site at infinite temperature, we find that it scales as $(\log N)/N$ for balanced trees and $N^{-4}$ for paths, where $N$ is the number of spin states.
\end{abstract}
\maketitle

\section{Introduction}
The star--triangle relation (STR) is an integrability condition for two-dimensional edge models \cite{baxter}. 
Let \(\mathcal X\) be the set of spin states. We denote by \(W_t(x,y)\) and \(B_t(x,y)\) the horizontal and vertical Boltzmann weights, respectively, where \(x,y\in\mathcal X\) and \(t\) is a spectral parameter. We consider the STR in the form (Fig.~\ref{fig:str})
\begin{align}
 &\sum_{x\in\mathcal X}B_v(b,x)W_{uv}(a,x)B_u(x,c)\nonumber\\
 &\qquad=W_u(a,b)B_{uv}(b,c)W_v(a,c),\label{STR}
\end{align}
where $a,b,c\in\mathcal X$ and $u,v$ are spectral parameters. Well-known examples of integrable edge models include the Ising and Potts models, the Fateev--Zamolodchikov model~\cite{fz}, the Kashiwara--Miwa model~\cite{km} and the chiral Potts model~\cite{cp1,cp2,bst,bkmst}. For further developments, see Refs.~\cite{bmv,master,spir,yamazaki,gs15,kels,ky,bs24,yam26,kas26,gk26,flw}.

In this paper, we construct rational solutions of Eq.~(\ref{STR}) associated with finite trees. The relation between Jones' spin models~\cite{jones} and distance-regular graphs has been studied in Refs.~\cite{harpe,nt21,nt25}. In our construction, the spin states are attached to the vertices of a tree. There are no restrictions on the values of neighboring spins, in contrast to the restricted solid-on-solid models \cite{abf,pasquier}.
We also investigate the thermal transport properties of the quantum spin chains obtained from the edge models.

\begin{figure}[t]
\centering
\begin{tikzpicture}[x=1cm,y=1cm,font=\scriptsize]
\begin{scope}[shift={(1.25,0)}]
\node[spin] (a) at (0,1.48){$a$};\node[spin] (b) at (-1,-.08){$b$};\node[spin] (c) at (1,-.08){$c$};\node[spin,fill=vert!15] (x) at (0,.56){$x$};
\draw[he] (a)--(x) node[midway,right]{$W_{uv}$};\draw[ve] (b)--(x) node[midway,above left]{$B_v$};\draw[ve] (x)--(c) node[midway,above right]{$B_u$};
\end{scope}
\node at (2.94,.64){$=$};
\begin{scope}[shift={(4.67,0)}]
\node[spin] (a) at (0,1.48){$a$};\node[spin] (b) at (-1,-.08){$b$};\node[spin] (c) at (1,-.08){$c$};
\draw[he] (a)--(b) node[midway,above left]{$W_u$};\draw[he] (a)--(c) node[midway,above right]{$W_v$};\draw[ve] (b)--(c) node[midway,below]{$B_{uv}$};
\end{scope}
\end{tikzpicture}
\caption{The star--triangle relation (\ref{STR}). The central spin $x$ is summed over. Blue edges carry the weights of type $W$, and green edges carry those of type $B$.}\label{fig:str}
\end{figure}
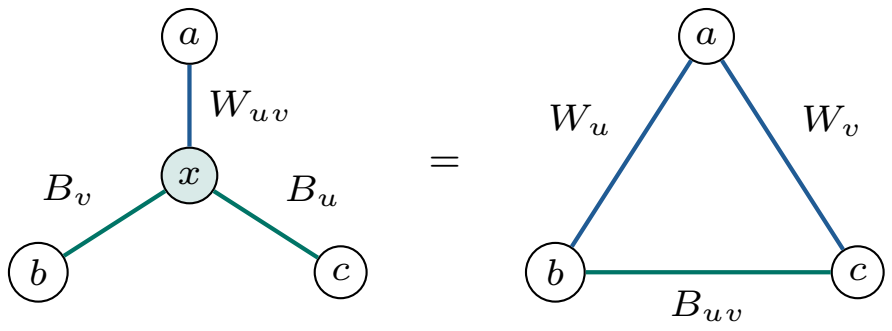

\begin{figure*}[t]
\centering
\begin{tikzpicture}[x=1cm,y=1cm,font=\scriptsize]
\newcommand{\statepair}[5]{%
 \draw[black!65,rounded corners=.6pt,fill=white] (#1-.39,#2-.15) rectangle (#1+.39,#2+.15);
 \ifnum#3=1\ifnum#5=1\fill[horiz!25,rounded corners=.5pt] (#1-.38,#2-.14) rectangle (#1-.01,#2+.14);\fi\ifnum#5=2\fill[horiz!25,rounded corners=.5pt] (#1-.38,#2-.14) rectangle (#1-.01,#2+.14);\fi\fi
 \ifnum#3=9\ifnum#5=9\fill[vert!28,rounded corners=.5pt] (#1-.38,#2-.14) rectangle (#1-.01,#2+.14);\fi\ifnum#5=2\fill[vert!28,rounded corners=.5pt] (#1-.38,#2-.14) rectangle (#1-.01,#2+.14);\fi\fi
 \draw[black!25] (#1,#2-.15)--(#1,#2+.15);
 \node[inner sep=0pt] at (#1-.19,#2){$#3$};\node[inner sep=0pt] at (#1+.19,#2){$#4$};}
\newcommand{\drawspace}[2]{%
 \begin{scope}[shift={#1}]
 \draw[black!65,thick] (0,0)--(1.12,0)--(2.24,0);
 \ifnum#2=2\draw[road,line width=1.1pt] (0,0)--(2.24,0);\fi
 \draw[black!40] (0,0)--(0,.48) (0,0)--(0,-.48) (1.12,0)--(1.12,.48) (2.24,0)--(2.24,.48) (2.24,0)--(2.24,-.48);
 \foreach \z/\name in {0/A,1.12/B,2.24/C}{\node[circle,draw=black!75,fill=white,inner sep=1.1pt,font=\scriptsize] at (\z,0){$\name$};}
 \statepair{0}{.48}{1}{2}{#2}\statepair{0}{-.48}{3}{4}{#2}\statepair{1.12}{.48}{5}{6}{#2}\statepair{2.24}{.48}{7}{8}{#2}\statepair{2.24}{-.48}{9}{10}{#2}
 \end{scope}}
\node[anchor=west,font=\bfseries\scriptsize] at (0,4.65){(a) Lattice and tree};
\begin{scope}[shift={(.84,2.55)}]
\foreach \x in {0,.55,1.10,1.65}{\draw[black!35] (\x,0)--(\x,1.65);}
\foreach \y in {0,.55,1.10,1.65}{\draw[black!35] (0,\y)--(1.65,\y);}
\foreach \x in {0,.55,1.10,1.65}{\foreach \y in {0,.55,1.10,1.65}{\fill[black!65] (\x,\y) circle (1pt);}}
\draw[he,line width=1.1pt] (.55,1.10)--(1.10,1.10);\draw[ve,line width=1.1pt] (.55,1.10)--(.55,.55);
\node[spin,fill=white,inner sep=1pt] at (.55,1.10){$x$};\node[spin,fill=white,inner sep=1pt] at (1.10,1.10){$y$};\node[spin,fill=white,inner sep=1pt] at (.55,.55){$z$};
\node[horiz,above] at (.825,1.20){$W_t$};\node[vert,left] at (.45,.825){$B_t$};
\end{scope}
\node[align=center] at (1.66,2.15){Same spin space at every site\\$X_{\mathcal T}=\{1,\ldots,10\}$};
\drawspace{(.53,1.06)}{2}
\node[road,above=2pt] at (1.09,1.06){$1$};\node[road,above=2pt] at (2.21,1.06){$1$};
\node[road] at (1.65,.15){$d(1,9)=1+1=2$};
\draw[black!20] (3.53,.05)--(3.53,4.73);
\node[anchor=west,font=\bfseries\scriptsize] at (3.78,4.65){(b) Horizontal edge};
\draw[he,line width=1.2pt] (5.38,3.74)--(9.04,3.74) node[midway,above=3pt]{$W_t(x_i,x_j)$};
\node[spin,fill=horiz!12] (hi) at (5.38,3.74){$i$};\node[spin,fill=horiz!12] (hj) at (9.04,3.74){$j$};
\draw[densely dashed,black!65] (hi.south)--(5.38,2.91);\draw[densely dashed,black!65] (hj.south)--(9.04,2.91);
\draw[black!35,rounded corners=2pt] (3.87,1.10) rectangle (6.89,2.91);
\draw[black!35,rounded corners=2pt] (7.53,1.10) rectangle (10.55,2.91);
\node[horiz] at (5.38,2.71){$x_i=1$};\node[vert] at (9.04,2.71){$x_j=9$};
\drawspace{(4.26,1.91)}{1}\drawspace{(7.92,1.91)}{9}
\node at (7.21,.77){$\pi(1)=A,\quad \pi(9)=C$};
\node[horiz] at (7.21,.28){$W_t(1,9)=t^{d(1,9)}=t^2$};
\draw[black!20] (10.89,.05)--(10.89,4.73);
\node[anchor=west,font=\bfseries\scriptsize] at (11.13,4.65){(c) Vertical edge};
\draw[ve,line width=1.2pt] (11.65,3.37)--(11.65,1.46);
\node[spin,fill=vert!12] (vi) at (11.65,3.37){$i$};\node[spin,fill=vert!12] (vj) at (11.65,1.46){$j$};
\node[vert,rotate=90] at (11.42,2.415){$B_t(x_i,x_j)$};
\foreach \yy in {3.37,1.46}{\draw[black!35,rounded corners=2pt] (12.24,\yy-.72) rectangle (16.22,\yy+.72);}
\draw[densely dashed,black!65] (vi.east)--(12.24,3.37);\draw[densely dashed,black!65] (vj.east)--(12.24,1.46);
\drawspace{(13.48,3.37)}{1}\drawspace{(13.48,1.46)}{9}
\node[horiz,align=center] at (12.79,3.37){$x_i$\\$=1$};\node[vert,align=center] at (12.79,1.46){$x_j$\\$=9$};
\node[vert] at (14.05,.28){$B_t(1,9)=\frac{d_t}{2}(t^*)^2$};
\end{tikzpicture}
\caption{An example with $q=2$ and $N=10$. (a) The square lattice and the tree $\mathcal T$ with five pairs of spin states. (b), (c) Horizontal and vertical Boltzmann weights for $x_i=1$ and $x_j=9$, respectively. In (a), row 1 of $W_t$ has two unit entries and row 5 has none. Since the number of vertices at each distance in a distance-regular graph is independent of the starting vertex, $W_t$ cannot be expressed as a function of distance on a distance-regular graph on $X_{\mathcal T}$.}\label{fig:model}
\end{figure*}
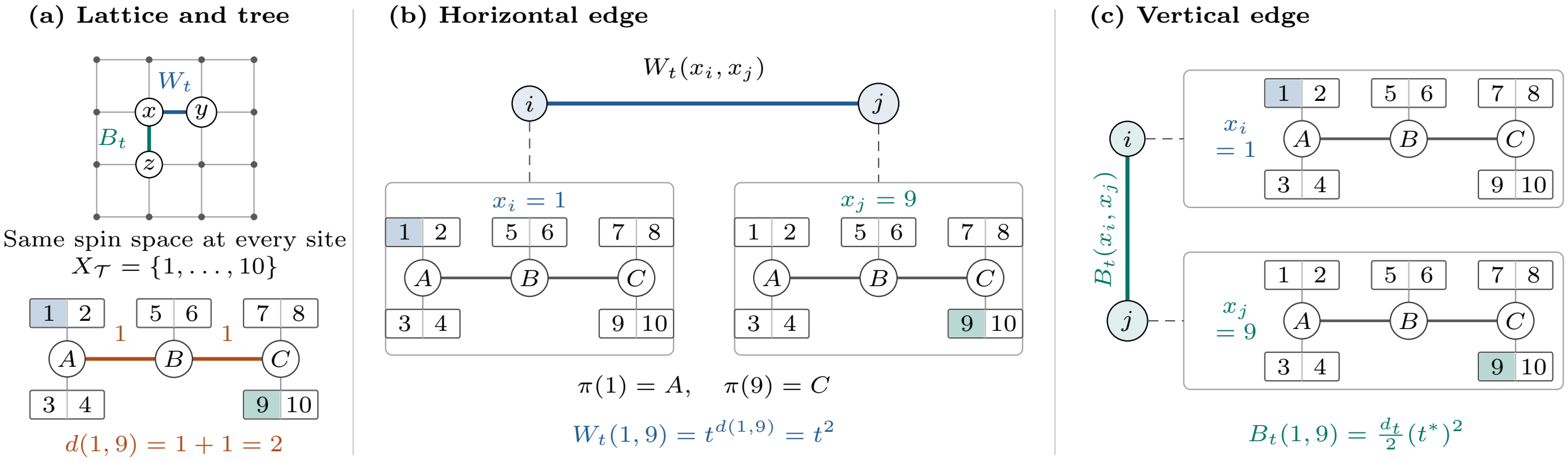

\section{Boltzmann weights and the star--triangle relation}
Let \(q\geq 2\) be an integer and \(\mathcal T\) a finite tree with \(n\) vertices. We denote by \(d_i\) the degree of the vertex \(i\) and assume \(d_i\leq q+1\). We attach \(q+1-d_i\) pairs of spin states to each vertex \(i\). The set of spin states \(X_{\mathcal T}\) is given by the disjoint union of these pairs.
Since $\sum_{i=1}^n d_i=2(n-1)$, the number $N$ of spin states is given by
\begin{equation}
 N=|X_{\mathcal T}|=2\sum_{i=1}^n(q+1-d_i)=2[(q-1)n+2].\label{N}
\end{equation}
For $x\in X_{\mathcal T}$, let $\bar x$ denote the other state in the same pair and $\pi(x)$ the vertex to which $x$ is assigned. For $x,y\in X_{\mathcal T}$, define $d(x,y)=d_{\mathcal T}(\pi(x),\pi(y))$,
where $d_{\mathcal T}(i,j)$ is the number of edges on the unique path from $i$ to $j$ in $\mathcal T$. Thus distinct states assigned to the same vertex have distance zero. Note that the tree vertices are not spin states.

We now introduce the Boltzmann weights of the edge model. Let \(t\) be a spectral parameter satisfying \(q^{-1/2}<t<1\). The Boltzmann weights \(W_t(x,y)\) for the horizontal edges  [Fig.~\ref{fig:model}(b)]
are given by
\begin{equation}
 W_t(x,y)=\begin{cases}
 U_t & y=x,\\
 V_t & y=\bar x,\\
 t^{d(x,y)} & \text{otherwise},
 \end{cases}\label{W}
\end{equation}
where
\begin{equation}
 U_t=\frac{\sqrt q-t}{t(\sqrt q\,t-1)},\qquad
 V_t=\frac{\sqrt q+t}{t(\sqrt q\,t+1)}.\label{UV}
\end{equation}
The Boltzmann weights \(B_t(x,y)\) for the vertical edges
 [Fig.~\ref{fig:model}(c)] are given by
\begin{align}
 B_t(x,y)&=\frac{d_t}{2}W_{t^*}(x,y),\label{B} \\
 d_t&=\frac{1-t^2}{qt^2-1},\qquad t^*=\frac{1}{\sqrt q\,t}.\nonumber
\end{align}
Both weights are symmetric in $x$ and $y$ and strictly positive.

Let \(\Lambda\) be an $L_1\times L_2$ square lattice with periodic boundary conditions. We denote by \(E_h\) and \(E_v\) the sets of horizontal and vertical edges, respectively. The partition function is given by
\begin{equation}
 Z_{\mathcal T}(t)=\sum_{\{x_i\in X_{\mathcal T}\}}
 \prod_{ij\in E_h}W_t(x_i,x_j)\prod_{ij\in E_v}B_t(x_i,x_j).\label{Z}
\end{equation}
For example, the states \(1,3,5,9\) in Fig.~\ref{fig:model} belong to different pairs. We have \(W_t(1,3)=1\), \(W_t(1,5)=t\) and \(W_t(1,9)=t^2\) since \(d(1,3)=0\), \(d(1,5)=1\) and \(d(1,9)=2\), respectively.

\emph{Star--triangle relation.---}
We show that the Boltzmann weights (\ref{W}) and (\ref{B}) satisfy the star--triangle relation (\ref{STR}) as a rational identity in $u,v$. The weights are positive for $u,v,uv\in(q^{-1/2},1)$.
Here we give an outline of the proof. A detailed proof is given in Appendix~\ref{app:str}.

We choose an arbitrary vertex of \(\mathcal T\) as the root and regard each pair of spin states as a leaf.
Then the root has \(q+1\) children and each of the other vertices of \(\mathcal T\) has \(q\) children. 

We denote by $j_x$ the distance from the root to $\pi(x)$. Let $h_{xy}$ be the number of edges common to the two paths from the root to $\pi(x)$ and $\pi(y)$. Then $d(x,y)=j_x+j_y-2h_{xy}$.

Regard $W_t,B_t$ as matrices indexed by the spin states. Let $S_t$ and $M$ be diagonal with $(S_t)_{xx}=t^{j_x}$ and $M_{xx}=q^{-j_x/2}/\sqrt2$. We introduce
\[
 W_t^{\rm r}=S_t^{-1}W_t S_t^{-1},\qquad B_t^{\rm r}=S_t B_t S_t.
\]
From Eq.~(\ref{W}) we obtain
\[
 W_t^{\rm r}(x,y)=\begin{cases}
 t^{-2j_x}U_t & y=x,\\
 t^{-2j_x}V_t & y=\bar x,\\
 t^{-2h_{xy}} & \text{otherwise}.
 \end{cases}
\]
Similarly, Eq.~(\ref{B}) and $tt^*=1/\sqrt q$ give $B_t^{\rm r}=d_t M W_{t^*}^{\rm r}M$.
For $x,y$ in different root branches, $W_t^{\rm r}(x,y)=1$ and $B_t^{\rm r}(x,y)=d_tM_{xx}M_{yy}$.
Substituting $W_t=S_tW_t^{\rm r}S_t$ and $B_t=S_t^{-1}B_t^{\rm r}S_t^{-1}$ into Eq.~(\ref{STR}), we obtain the common factor $(uv)^{j_a}v^{-j_b}u^{-j_c}$ on both sides since $S_{uv}=S_uS_v$. Hence it suffices to prove Eq.~(\ref{STR}) for $W_t^{\rm r}$ and $B_t^{\rm r}$ instead of $W_t$ and $B_t$.

We rewrite the star--triangle relation in matrix form. We fix the external spin $a$ in Fig.~\ref{fig:str} and introduce the diagonal matrix $G_t^{\rm r}$ with diagonal entries $(G_t^{\rm r})_{xx}=W_t^{\rm r}(a,x)$. We have
\begin{equation}\label{STRentries}
\begin{aligned}
 (B_v^{\rm r}G_{uv}^{\rm r}B_u^{\rm r})_{bc}
 &=\sum_x B_v^{\rm r}(b,x)W_{uv}^{\rm r}(a,x)B_u^{\rm r}(x,c),\\
 (G_u^{\rm r}B_{uv}^{\rm r}G_v^{\rm r})_{bc}
 &=W_u^{\rm r}(a,b)B_{uv}^{\rm r}(b,c)W_v^{\rm r}(a,c).
\end{aligned}
\end{equation}
Hence the star--triangle relation is equivalent to the matrix identity
\[
 B_v^{\rm r}G_{uv}^{\rm r}B_u^{\rm r}=G_u^{\rm r}B_{uv}^{\rm r}G_v^{\rm r}
\]
for all $a\in X_{\mathcal T}$.

Let $X_i$ be the set of states in the $i$th branch of the root ($i=1,\ldots,q+1$). We divide the sum over $x$ in Eq.~(\ref{STRentries}) according to these branches. We denote the diagonal blocks of $W_t^{\rm r}$ and $B_t^{\rm r}$ by
\[
 F_t^{(i)}=(W_t^{\rm r}(x,y))_{x,y\in X_i},\quad C_t^{(i)}=(B_t^{\rm r}(x,y))_{x,y\in X_i}.
\]
With $p_i=(M_{xx})_{x\in X_i}$, the off-diagonal blocks of $B_t^{\rm r}$ are $d_tp_ip_j\T$. We define $A_t^{(i)}=C_t^{(i)}-d_tp_ip_i\T$.

We calculate $F_t^{(i)}$ and $C_t^{(i)}$ recursively, measuring $j_x$ and $h_{xy}$ from the root of each subtree. If the $i$th branch consists of a single pair, $j_x=0$ for $x\in X_i$ and Eqs.~(\ref{W}) and (\ref{B}) give
\[
\begin{gathered}
 F_t^{(i)}=\begin{pmatrix}U_t&V_t\\V_t&U_t\end{pmatrix},\qquad
 p_i=\frac1{\sqrt2}\binom11,\\
 C_t^{(i)}=\frac{d_t}{2}F_{t^*}^{(i)},\quad A_t^{(i)}=p_ip_i\T+t(I-p_ip_i\T).
\end{gathered}
\]

Suppose that a vertex has $k$ children. Let $X_i$ be the set of states in the $i$th branch, $i=1,\ldots,k$. For $x\in X_i$ and $y\in X_j$ with $i\ne j$, we have $h_{xy}=0$ when measured from this vertex. Hence
\[
 (\widetilde W_t)_{ij}=\begin{cases}
 F_t^{(i)}&i=j,\\
 J_{ij}&i\ne j,
 \end{cases}\quad
 (\widetilde B_t)_{ij}=\begin{cases}
 C_t^{(i)}&i=j,\\
 d_tp_ip_j\T&i\ne j,
 \end{cases}
\]
where $J_{ij}$ is the $|X_i|\times|X_j|$ matrix with all entries equal to one. Putting $A_t^\oplus=\bigoplus_{i=1}^k A_t^{(i)}$ and $h=(p_1\T,\ldots,p_k\T)\T$, we have $\widetilde B_t=A_t^\oplus+d_thh\T$.

Suppose now that the vertex is not the root, so that $k=q$. We regard the subtree rooted at this vertex as a branch of its parent. Since both $j_x$ and $h_{xy}$ increase by one when measured from the parent, we obtain
\begin{equation}
 F'_t=t^{-2}\widetilde W_t,\quad C'_t=t^2\widetilde B_t,\quad p'=h/\sqrt q.
 \label{join}
\end{equation}
Since $(p')\T p'=q^{-1}\sum_i p_i\T p_i$ and $p_i\T p_i=1$ for a pair, all $p_i$ are unit vectors. By (\ref{join}) and $(qt^2-1)d_t=1-t^2$,
\[
 A'_t=C'_t-d_tp'(p')\T=t^2 A_t^\oplus+(1-t^2)p'(p')\T.
\]

Using this recursion, we can show by induction that $A_t^{(i)}p_i=p_i$ and $A_u^{(i)}A_v^{(i)}=A_{uv}^{(i)}$.

For $a\in X_1\cup\cdots\cup X_k$, let $G_t$ be the diagonal matrix with entries $(G_t)_{xx}=\widetilde W_t(a,x)$. We set $w=uv$. In Appendix~\ref{app:str}, we prove that
\begin{equation}
 \widetilde B_vG_w\widetilde B_u-G_u\widetilde B_wG_v=(k-q-1)d_ud_vhh\T.\label{defect}
\end{equation}
At the root of $\mathcal T$, $k=q+1$ and hence the right-hand side of Eq.~(\ref{defect}) vanishes. Since $\widetilde W_t=W_t^{\rm r}$, $\widetilde B_t=B_t^{\rm r}$ and $G_t=G_t^{\rm r}$, it follows from Eq.~(\ref{STRentries}) that the rooted weights satisfy the STR for all $a\in X_{\mathcal T}$. This proves Eq.~(\ref{STR}).

As an example, we consider the case where $a,b,c$ belong to the same branch of the root. We number the branches so that $a,b,c\in X_1$. Since $W_t^{\rm r}(a,x)=1$ for $x\notin X_1$, we have $G_t=P_t\oplus I$, where $P_t$ is diagonal with $(P_t)_{xx}=F_t^{(1)}(a,x)$ for $x\in X_1$.

Write $C_t=C_t^{(1)}$ and $p=p_1$. The contribution from $x\in X_1$ to the sum in Eq.~(\ref{STRentries}) is $(C_vP_wC_u)_{bc}$, while the product of the three weights on the triangle is $(P_uC_wP_v)_{bc}$. One of the induction hypotheses for this branch is [Eq.~(\ref{E3})] $C_vP_wC_u-P_uC_wP_v=-qd_ud_vpp\T$. For each $i\ne1$, the contribution from $x\in X_i$ is the $(b,c)$ entry of $(d_vpp_i\T)(d_up_ip\T)=d_ud_vpp\T$,
since $p_i\T p_i=1$. The contributions from the remaining $q$ branches thus cancel the difference.

\section{Transfer matrices and quantum Hamiltonians}
\begin{figure}[t]
\centering
\begin{tikzpicture}[x=1cm,y=1cm,font=\scriptsize]
\foreach \i/\z in {0/{j-1},1/j,2/{j+1},3/{j+2}}{
 \coordinate (x\i) at (1.9*\i+1.15,1.44);
 \coordinate (y\i) at (1.9*\i+.20,.49);
 \draw[ve] (x\i)--(y\i);
 \node[above=1pt] at (x\i){$x_{\z}$};
 \node[below=1pt] at (y\i){$y_{\z}$};}
\foreach \i/\k in {0/1,1/2,2/3}{\draw[he](x\i)--(y\k);}
\draw[he](-.28,.97)--(y0) (x3)--(7.33,.96);
\foreach \i in {0,...,3}{\node[iv] at (x\i){};\node[iv] at (y\i){};}
\node[vert] at (2.24,1.23){$B_u$};
\node[horiz] at (3.87,1.23){$W_u$};
\end{tikzpicture}
\caption{Each spin $x_j$ on one diagonal couples to $y_j$ through
the weights $B_u$ and to $y_{j+1}$ through the weights $W_u$.}\label{fig:strip}
\end{figure}
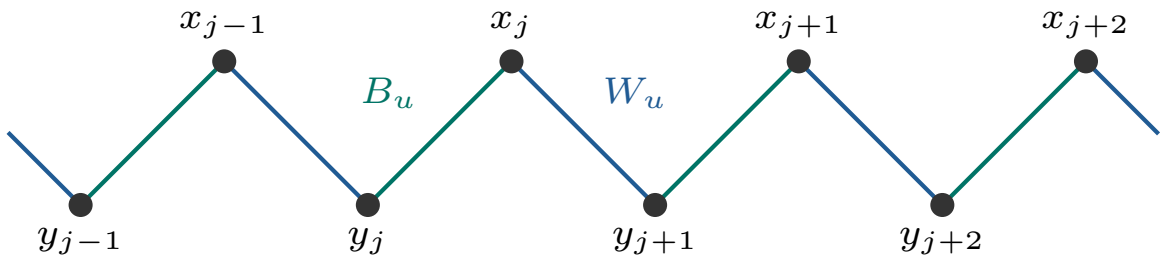

For a periodic chain of $L\ge4$ sites, we consider the diagonal-to-diagonal transfer matrix $T_u$ (Fig.~\ref{fig:strip}),
\begin{equation}
 (T_u)_{\boldsymbol x,\boldsymbol y}
 =\prod_{j=1}^L B_u(x_j,y_j)W_u(x_j,y_{j+1}),
 \label{transfer}
\end{equation}
where $\boldsymbol x,\boldsymbol y\in X_{\mathcal T}^L$ and $y_{L+1}=y_1$. From the STR, we obtain $[T_u,T_v]=0$ by the standard procedure~\cite{martins} (see Appendix~\ref{app:inverse}).

Write $F(s)=F_{e^{-s}}$ for $F=T,B,W$. Primes now denote derivatives with respect to $s$. Taking the limit $t\to1$ in Eqs.~(\ref{W}) and (\ref{B}), we obtain $W_1(x,y)=1$ and $B_1(x,y)=\delta_{xy}$. Hence $T(0)=I$ and $\partial_s\log T(s)|_{s=0}=T'(0)$. We define the Hermitian Hamiltonian on $(\mathbb C^N)^{\otimes L}$ by
\begin{equation}
 H=-T'(0)+L(b_0+w_0)I=\sum_{j=1}^L(D_{j,j+1}-K_j),\label{ham}
\end{equation}
where $b_0=1/(q-1)-1/2$ and $w_0=2(q+\sqrt q)/(q-1)$. All spin sums run over $X_{\mathcal T}$. Differentiating Eq.~(\ref{transfer}), we obtain
\[
 D=\sum_{x,y}D_{xy}|x,y\rangle\langle x,y|,\quad
 K=\sum_{x,y}K_{xy}|x\rangle\langle y|,
\]
with $D_{xy}=w_0-W'(0)_{xy}$ and $K_{xy}=B'(0)_{xy}-b_0\delta_{xy}$. Thus $D_{xx}=K_{xx}=0$. From Eqs.~(\ref{W}) and (\ref{B}), we obtain
\begin{equation}
 K_{x\bar x}=\frac{q+1}{2(q-1)},\qquad D_{x\bar x}=\frac{4\sqrt q}{q-1},\label{pairkd}
\end{equation}
and for $y\notin\{x,\bar x\}$,
\begin{equation}
 K_{xy}=\frac{q^{-d(x,y)/2}}{q-1},\qquad D_{xy}=d(x,y)+w_0.\label{kd}
\end{equation}
Differentiating the inversion relation $B(s)B(-s)=I$ (Appendix~\ref{app:inverse}) twice at $s=0$ gives $B''(0)=B'(0)^2$. Since $B'(0)=K+b_0I$, we have
\begin{equation}
 \sum_{y\in X_{\mathcal T}} K_{xy}^2=B''(0)_{xx}-b_0^2
 =\frac{q^2+10q+1}{4(q-1)^2}\equiv\kappa_q.\label{strength}
\end{equation}
Thus $\kappa_q$ is independent of $x$ and $\mathcal T$.

\section{Energy current and thermal transport}
We write $H=\sum_j e_j$ with $e_j=(D_{j-1,j}+D_{j,j+1})/2-K_j$. From the continuity equation, we obtain the total energy current
\[
 J=\sqrt{-1}\sum_j[e_j,e_{j+1}]=\sum_j J_j,
\]
where $J_j=\tfrac{\sqrt{-1}}{2}[K_j,D_{j-1,j}-D_{j,j+1}]$. Let $a_{xy}(z)=D_{zy}-D_{zx}$. In the basis $|l,x,r\rangle$ for sites $j-1,j,j+1$, we have
\begin{equation}
 \langle l,x,r|J_j|l,y,r\rangle
 =\tfrac{\sqrt{-1}}{2}K_{xy}[a_{xy}(l)-a_{xy}(r)].\label{current}
\end{equation}

To show that $[H,J]=0$, we consider the second logarithmic derivative of the transfer matrix,
\[
 Q_2=\left.\partial_s^2\log T(s)\right|_{s=0}=T''(0)-T'(0)^2.
\]
Using Eq.~(\ref{transfer}) and the inversion relations $B''(0)=B'(0)^2$ and $W''(0)_{xy}=(W'(0)_{xy})^2$, we obtain (Appendix~\ref{app:current})
\[
 Q_2=\sum_j[K_j,D_{j,j+1}-D_{j-1,j}]=2\sqrt{-1}\,J.
\]
Since $T'(0)$ commutes with $Q_2$, Eq.~(\ref{ham}) gives $[H,J]=0$.

At infinite temperature we use $\langle O\rangle_0=N^{-L}\operatorname{Tr}O$.
Averaging $D_{zx}$ first over $z$ and then over $x$ gives
\[
 g(x)=\frac1N\sum_z D_{zx},\qquad
 \bar e=\frac1N\sum_x g(x)=\frac{\langle H\rangle_0}{L}.
\]
We denote the variances per site by
\[
 \sigma_J^2=\frac{\langle J^2\rangle_0}{L},\qquad
 \sigma_H^2=\frac{\langle(H-L\bar e I)^2\rangle_0}{L}.
\]
For $j\ne k$, $J_jJ_k$ changes two spins and has zero diagonal. Thus $\langle J_jJ\rangle_0=\langle J_j^2\rangle_0$. Averaging $[a_{xy}(l)-a_{xy}(r)]^2$ in Eq.~(\ref{current}) over $l,r$ gives $(2/N)\sum_z\widetilde a_{xy}(z)^2$, where $\widetilde a_{xy}(z)=a_{xy}(z)-g(y)+g(x)$. For adjacent bonds, averaging over the outer spins first gives $\langle D_{j-1,j}D_{j,j+1}\rangle_0=N^{-1}\sum_x g(x)^2$. Using Eq.~(\ref{strength}), we obtain
\begin{align}
 \sigma_J^2&=\frac1{2N^2}\sum_{x,y,z}K_{xy}^2\widetilde a_{xy}(z)^2,\label{trace}\\
 \sigma_H^2&=\kappa_q+\frac1{N^2}\sum_{x,y}D_{xy}^2
 +\frac2N\sum_x g(x)^2-3\bar e^2.\label{variance}
\end{align}

Since $J$ is quadratic in the local energies, we set
\[
 \widehat H=\frac{H-L\bar e I}{\sigma_H},\qquad \widehat J=\frac{J}{\sigma_H^2},
\]
so that $\langle\widehat H^2\rangle_0/L=1$. Since $[\widehat H,\widehat J]=0$, the Kubo formula~\cite{kubo,zotos,ks} gives the real part of the thermal conductivity as $\operatorname{Re}\kappa_{\rm th}(\omega)=2\pi D_{\rm th}(\beta)\delta(\omega)$.
In units $k_{\rm B}=\hbar=1$, the thermal Drude weight is
\begin{equation}
 D_{\rm th}(\beta)=\frac{\beta^2}{2}R(\beta),\quad
 R(\beta)=\lim_{L\to\infty}\frac{\langle\widehat J^2\rangle_\beta}{L}.\label{defR}
\end{equation}
Here $\langle O\rangle_\beta=\operatorname{Tr}(Oe^{-\beta\widehat H})/\operatorname{Tr}(e^{-\beta\widehat H})$. Since $R(0)=\sigma_J^2/\sigma_H^4$, the high-temperature expansion at fixed $N$ (Appendix~\ref{app:drude} and Refs.~\cite{araki,nguyen}) gives
\[
 D_{\rm th}(\beta)=\frac{\beta^2 \sigma_J^2}{2\sigma_H^4}+O(\beta^3).
\]

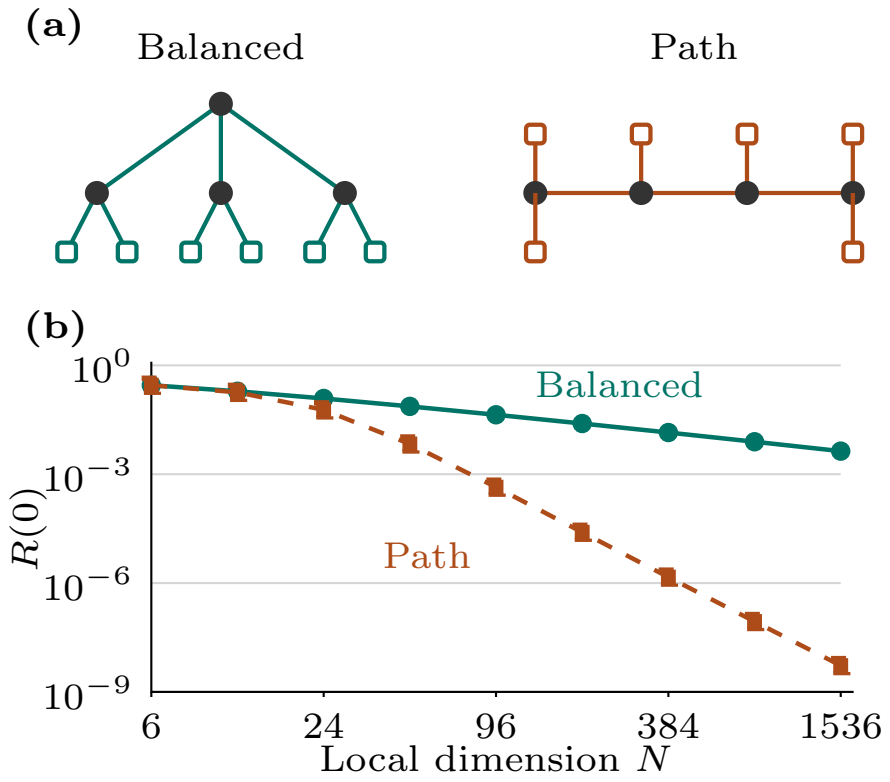
\begin{figure}[t]
\centering
\begin{tikzpicture}[x=1cm,y=1cm,font=\scriptsize]
\node[anchor=west,font=\bfseries\scriptsize] at (-.2,4.50){(a)};
\begin{scope}[shift={(1.22,3.40)}]
\draw[ve] (0,.59)--(-.82,0) (0,.59)--(0,0) (0,.59)--(.82,0);
\foreach \x in {-.82,0,.82}{\draw[ve] (\x,0)--(\x-.20,-.39) node[pair,minimum size=3.5pt,inner sep=0pt]{};\draw[ve] (\x,0)--(\x+.20,-.39) node[pair,minimum size=3.5pt,inner sep=0pt]{};\node[iv] at (\x,0){};}
\node[iv] at (0,.59){};\node at (0,.97){Balanced};
\end{scope}
\begin{scope}[shift={(3.3,3.40)}]
\draw[road,thick] (0,0)--(2.1,0);
\foreach \x in {0,.7,1.4,2.1}{\draw[road,thick] (\x,0)--(\x,.39) node[pair,minimum size=3.5pt,inner sep=0pt]{};\node[iv] at (\x,0){};}
\foreach \x in {0,2.1}{\draw[road,thick] (\x,0)--(\x,-.39) node[pair,minimum size=3.5pt,inner sep=0pt]{};}
\node at (1.05,.97){Path};
\end{scope}
\node[anchor=west,font=\bfseries\scriptsize] at (-.2,2.50){(b)};
\begin{scope}[shift={(.76,.10)},x=.57cm,y=.24cm]
\foreach \y/\lab in {0/-9,3/-6,6/-3,9/0}{\draw[black!16] (0,\y)--(8,\y);\node[anchor=east] at (0,\y){$10^{\lab}$};}
\draw (0,9.1)--(0,0)--(8.15,0);
\foreach \x/\lab in {0/6,2/24,4/96,6/384,8/1536}{\draw (\x,0)--(\x,-.14) node[below]{$\lab$};}
\node at (4,-1.83){Local dimension $N$};\node[rotate=90] at (-1.43,4.5){$R(0)$};
\draw[vert,line width=.85pt] plot[mark=*,mark size=1.4pt] coordinates {(0,8.451565)(1,8.285234)(2,8.086866)(3,7.868810)(4,7.637416)(5,7.396384)(6,7.148060)(7,6.894027)(8,6.635401)};
\draw[road,dashed,line width=.85pt] plot[mark=square*,mark size=1.4pt] coordinates {(0,8.451565)(1,8.256160)(2,7.772562)(3,6.832919)(4,5.642555)(5,4.399917)(6,3.163581)(7,1.939904)(8,.725111)};
\node[vert,anchor=west] at (4.25,8.48){Balanced};\node[road] at (3.2,3.76){Path};
\end{scope}
\end{tikzpicture}
\caption{(a) A balanced tree and a path for $q=2$ and $N=12$. Each open square represents a pair of states. For $x\ne y$, $W_t(x,y)$ takes three distinct values for the balanced tree and five for the path. (b) The scale-invariant current variance $R(0)$, calculated from Eqs.~(\ref{trace}) and (\ref{variance}) for $N=6\cdot2^m$, $m=0,\ldots,8$. Both axes are logarithmic. The models have the same $\kappa_2$.}\label{fig:transport}
\end{figure}

\section{Balanced trees and paths}
We compare $R(0)$ for two quantum spin chains associated with a balanced tree (B) and a path (P) with the same number of spin states. We call a tree balanced if it admits a root for which $j_x=m$ for every spin state $x$, with $m\ge0$. When each pair is counted as a leaf, the root has $q+1$ children and every other vertex of $\mathcal T$ has $q$ children. Hence $N=2(q+1)q^m$. For $q=2$, Fig.~\ref{fig:transport} shows (a) the trees at $N=12$ and (b) $R(0)$ versus $N$.

For the balanced tree, we have $g(x)=\bar e$ and hence $\widetilde a_{xy}(z)=a_{xy}(z)$. With the $N\times N$ matrices $\mathcal D=(D_{xy})$ and $\mathcal L=(\kappa_q\delta_{xy}-K_{xy}^2)$, Eqs.~(\ref{strength}), (\ref{trace}) and (\ref{variance}) give
\[
 \sigma_{J,\B}^2=\frac{\operatorname{Tr}(\mathcal L\mathcal D^2)}{N^2},\quad
 \sigma_{H,\B}^2=\kappa_q+\frac{\operatorname{Tr}\mathcal D^2}{N^2}-\bar e^2.
\]
We find that $\mathcal D$ and $\mathcal L$ are simultaneously diagonalizable with the following joint spectrum (Appendix~\ref{app:spectrum}).
\[
\begin{array}{ccc}
 \mathcal D & \mathcal L & \text{Multiplicity}\\ \hline
 N\bar e & 0 & 1\\[3pt]
 -\dfrac{4\sqrt q}{q-1}&\kappa_q+K_{x\bar x}^2&N/2\\[7pt]
 -\dfrac{4q^{m-j+1}}{q-1}&\dfrac{2(q+1)q^{j-m}}{(q-1)^2}&M_j
\end{array}
\]
where $0\le j\le m$, $M_0=q$ and $M_j=(q+1)q^{j-1}(q-1)$ for $j\ge1$. Evaluating the traces, we obtain
\begin{equation}
 \begin{aligned}
 \sigma_{J,\B}^2&=A_q\frac{4m(q-1)+5q+1}{N},\\
 \sigma_{H,\B}^2&=\kappa_q+\frac{4q(q^2+q+1)}{(q^2-1)^2},
 \end{aligned}\label{bare}
\end{equation}
where $A_q=4q(q+1)/(q-1)^4$.

We next consider the path with vertices numbered consecutively from $1$ to $n$. We take $n\to\infty$ at fixed $q$. To evaluate Eq.~(\ref{trace}), let $\pi(x)=i$ and $\pi(y)=i+d$ with $d\ge1$ fixed. By Eq.~(\ref{kd}), $a_{xy}(z)=d$ for $\pi(z)<i$ and $a_{xy}(z)=-d$ for $\pi(z)>i+d$. Each interior vertex carries $2(q-1)$ states. Thus, if $i/n\to u\in(0,1)$, the fractions of states $z$ to the left of $i$ and to the right of $i+d$ tend to $u$ and $1-u$, respectively. It follows that
\[
 \frac1N\sum_z\widetilde a_{xy}(z)^2\to d^2-d^2(2u-1)^2=4d^2u(1-u).
\]
The contribution to Eq.~(\ref{trace}) from $d=0$ is $O(n^{-1})$. Since $|a_{xy}(z)|\le d+O(1)$, the contribution from each $d\ge1$ is $O((d+1)^2q^{-d})$ uniformly in $n$. We can therefore take the limit term by term in the sum over $d$. For each pair of interior vertices $i$ and $i+d$, there are $2[2(q-1)]^2$ ordered pairs of states, including both $(x,y)$ and $(y,x)$. Using Eq.~(\ref{kd}) and $N/n\to2(q-1)$, we obtain
\[
 \sigma_{J,\p}^2\to\frac{8}{q-1}\sum_{d=1}^\infty d^2q^{-d}
 \int_0^1 u(1-u)\,du=\frac{A_q}{3}.
\]

To evaluate $\sigma_{H,\p}^2$, put $u=\pi(x)/n$ and $v=\pi(y)/n$. Then $D_{xy}/n=|u-v|+O(n^{-1})$ and $g(x)/n=f(u)+O(n^{-1})$, where $f(u)=\int_0^1|u-v|\,dv=u^2-u+1/2$. Substituting into Eq.~(\ref{variance}) and evaluating the Riemann integrals, we obtain $\sigma_{H,\p}^2=n^2/15+O(n)$.
Thus $R_{\B}(0)$ and $R_{\p}(0)$ decay as $N^{-1}\log N$ and $N^{-4}$, respectively. Since $N=2(q+1)q^m$ and Eq.~(\ref{N}) gives $n=(N-4)/[2(q-1)]$, we find
\begin{equation}
 \frac{R_{\B}(0)}{R_{\p}(0)}
 =\frac{\sigma_{J,\B}^2}{\sigma_{J,\p}^2}
 \left(\frac{\sigma_{H,\p}^2}{\sigma_{H,\B}^2}\right)^2
 \sim c_q N^3\log N.\label{scaling}
\end{equation}
Here $c_q=[300(q-1)^3\sigma_{H,\B}^4\log q]^{-1}$. For $q=2$, the ratio increases from $1.07$ at $N=12$ to $9.65\times10^3$ at $N=384$ [Fig.~\ref{fig:transport}(b)].

\section{Discussion}
\emph{Bulk free energy.---}For $t=e^{-s}$ with $0<s<\tfrac12\log q$, we conjecture that for every tree $\mathcal T$ satisfying the degree bound,
\begin{equation}
 \lim_{L_1,L_2\to\infty}\frac{\log Z_{\mathcal T}(t)}{L_1L_2}
 =2s+4\sum_{k=1}^{\infty}\frac{\sinh(2ks)}{k(q^k+1)}.\label{pressure}
\end{equation}
With Baxter's variables set to $q_{\rm Bx}=q^{-1}$ and $w_{\rm Bx}=t$, the right-hand side of Eq.~(\ref{pressure}) equals $-f_b+\log[qd_t/(q+1)]$, where $f_b$ is the bulk free energy of the self-dual Potts model with $Q=(q+1)^2/q$~\cite[\mbox{Eq.}~(3.28)]{baxterfree}. The logarithmic term accounts for multiplying each vertical Potts weight by $qd_t/(q+1)$.

\begin{acknowledgments}
This work was partially supported by JSPS KAKENHI Grant Number JP26K06839.
\end{acknowledgments}
\emph{AI Use Disclosure.---} ChatGPT 6 assisted with 
mathematical exploration of the integrable edge models, numerical calculations and English language editing. The author takes full responsibility for the manuscript.

\appendix
\counterwithout{equation}{section}
\section{Proof of the star--triangle relation}\label{app:str}

Let $\nu$ be the number of vertices of $\mathcal T$ in a branch. We omit the branch index $i$ from $F_t,C_t,A_t,p$. For fixed $a$ in the branch let $P_t$ be diagonal with $(P_t)_{xx}=F_t(a,x)$. Recall that $C_t=A_t+d_tpp\T$. Setting $w=uv$, we prove the following identities simultaneously by induction on $\nu$.
\begin{align}
 p\T P_wp&=1+qd_w,\label{E1}\\
 d_u C_vP_wp+d_v(1+qd_u)p&=d_wP_up,\label{E2}\\
 C_vP_wC_u+qd_ud_vpp\T&=P_uC_wP_v.\label{E3}
\end{align}
\begin{equation}
 \begin{gathered}
 p\T p=1,\qquad A_t\T=A_t,\qquad A_1=I,\\
 A_tp=p,\qquad A_uA_v=A_w.
 \end{gathered}
 \label{EA}
\end{equation}

Equation~(\ref{E3}) gives the difference between the two sides of the star--triangle relation when the external spins and the summation variable are restricted to the same branch. We show that this difference retains the same rank-one form when $q$ branches are joined and the resulting subtree is viewed from its parent. At the root, the additional branch cancels the difference.

\smallskip\noindent\textit{Initial step.}
For a single pair ($\nu=0$), we use the basis $(|a\rangle\pm|\bar a\rangle)/\sqrt2$. Put $f_t=1+qd_t$, $e_t=1+d_t=t^2f_t$ and $b_t=\sqrt q\,d_t/t$. Using $U_t=f_t+b_t$ and $V_t=f_t-b_t$, we can easily check that
\begin{equation}
 A_t=\begin{pmatrix}1&0\\0&t\end{pmatrix},\quad
 C_t=\begin{pmatrix}e_t&0\\0&t\end{pmatrix},\quad
 P_t=\begin{pmatrix}f_t&b_t\\b_t&f_t\end{pmatrix}.
\end{equation}
In this basis $p=(1,0)\T$, so Eqs.~(\ref{E1}) and (\ref{EA}) follow immediately. To prove Eqs.~(\ref{E2}) and (\ref{E3}), we first show
\begin{align}
 d_w-d_u-d_v&=(q+1+qd_w)d_ud_v,\label{Escalar1}\\
 f_w-f_uf_v&=qd_ud_vf_w,\label{Escalar2}\\
 f_v(d_w-d_u)&=u^2f_uf_wd_v.\label{Escalar3}
\end{align}
Expanding $e_wf_uf_v=f_we_ue_v$ gives Eq.~(\ref{Escalar1}). Substituting $f_t=1+qd_t$ in Eq.~(\ref{Escalar2}) and dividing by $q$ gives the same equation. For Eq.~(\ref{Escalar3}), $w=uv$ gives
$d_w-d_u=\frac{(q-1)u^2(1-v^2)}{(qw^2-1)(qu^2-1)}=u^2 f_uf_w\frac{1-v^2}{q-1}.$
Multiplying by $f_v$ gives Eq.~(\ref{Escalar3}) since
$f_v(1-v^2)=(q-1)d_v$.

Equation~(\ref{E2}) reads $d_ue_vf_w=(d_w-d_v)f_u$ and $d_uvb_w=d_wb_u$. These follow from Eq.~(\ref{Escalar3}) with $u,v$ interchanged and from $w=uv$, respectively. For Eq.~(\ref{E3}) the diagonal entries give
\begin{align*}
 e_ve_uf_w+qd_ud_v&=e_wf_uf_v+wb_ub_v,\\
 wf_w&=e_wb_ub_v+wf_uf_v.
\end{align*}
The first equality follows from
$e_ve_uf_w=e_wf_uf_v$ and $wb_ub_v=qd_ud_v$.
Dividing the second by $w$ gives Eq.~(\ref{Escalar2}). The upper-right entry $ue_vb_w=e_wf_ub_v+wb_uf_v$ reduces to Eq.~(\ref{Escalar3}) upon division by $\sqrt q\,v$. Interchanging $u$ and $v$ gives the lower-left entry.

\smallskip\noindent\textit{Induction step.}
Suppose that we join $k$ branches at a vertex, with $k=q+1$ at the root and $k=q$ elsewhere. Assume Eqs.~(\ref{E1})--(\ref{EA}) for each branch. We number them so that $a\in X_1$ and set $p=p_1$, $C_t=C_t^{(1)}$, $(P_t)_{xx}=F_t^{(1)}(a,x)$ on $X_1$.
For the remaining $k-1$ branches, we introduce
$z=(p_2\T,\ldots,p_k\T)\T,$ $R_t=\bigoplus_{i=2}^k A_t^{(i)}.$
By Eq.~(\ref{EA}), $z\T z=\sum_{i=2}^k p_i\T p_i=k-1$ and $R_vR_u=\bigoplus_{i=2}^k A_v^{(i)}A_u^{(i)}=R_w$. Since $A_t^{(i)}p_i=p_i$, we have $R_tz=z$ and, by symmetry, $z\T R_t=z\T$.

For $x\in X_1$, $\widetilde W_t(a,x)=F_t^{(1)}(a,x)$. Otherwise the paths to $a$ and $x$ share no edge, so $\widetilde W_t(a,x)=1$. Hence $G_t=P_t\oplus I$. With the same partition we have
\begin{equation}
 \widetilde B_t=\begin{pmatrix}
 C_t&d_tpz\T\\d_tzp\T&R_t+d_tzz\T
 \end{pmatrix}.\label{EMblock}
\end{equation}

To prove the star--triangle relation, we show that
\begin{align*}
 \Delta&:=\widetilde B_vG_w\widetilde B_u-G_u\widetilde B_wG_v\\
 &=(k-q-1)d_ud_vhh\T,
 \qquad h=(p\T,z\T)\T.
\end{align*}
For $k=q+1$ this gives $\Delta=0$. For $k=q$ we will use $\Delta=-d_ud_vhh\T$ to prove Eq.~(\ref{E3}) for the new branch. Write
$\Delta=\left(\begin{smallmatrix} \Delta_{11}&\Delta_{12}\\ \Delta_{21}&\Delta_{22}  \end{smallmatrix}\right).$
Using Eq.~(\ref{EMblock}) and $z\T z=k-1$, we obtain
\begin{align*}
 \Delta_{11}
 &=C_vP_wC_u+(d_vpz\T)(d_uzp\T)-P_uC_wP_v\\
 &=C_vP_wC_u-P_uC_wP_v+(k-1)d_ud_vpp\T\\
 &=-qd_ud_vpp\T+(k-1)d_ud_vpp\T\\
 &=(k-q-1)d_ud_vpp\T,
\end{align*}
where the third equality uses Eq.~(\ref{E3}) for the first branch.
Next, using $z\T R_u=z\T$ and $z\T z=k-1$, we obtain
\begin{align*}
 \Delta_{12}
 &=d_uC_vP_wpz\T+d_vpz\T(R_u+d_uzz\T)-d_wP_upz\T\\
 &=(d_uC_vP_wp-d_wP_up)z\T+d_v[1+(k-1)d_u]pz\T\\
 &=d_v[-(1+qd_u)+1+(k-1)d_u]pz\T\\
 &=(k-q-1)d_ud_vpz\T,
\end{align*}
where Eq.~(\ref{E2}) gives the third equality.
Since $G_t$ and $\widetilde B_t$ are symmetric, $\Delta_{21}(u,v)=\Delta_{12}(v,u)\T=(k-q-1)d_ud_vzp\T$.
Using $R_vR_u=R_w$, $R_vz=z$ and $z\T R_u=z\T$, we find
\begin{align*}
 \Delta_{22}
 &=d_ud_v z(p\T P_wp)z\T\\
 &\quad+(R_v+d_vzz\T)(R_u+d_uzz\T)-R_w-d_wzz\T\\
 &=[d_u+d_v-d_w+d_ud_v(p\T P_wp+z\T z)]zz\T\\
 &=[d_u+d_v-d_w+(k+qd_w)d_ud_v]zz\T\\
 &=[-(q+1+qd_w)+k+qd_w]d_ud_vzz\T\\
 &=(k-q-1)d_ud_vzz\T,
\end{align*}
where the third equality uses Eq.~(\ref{E1}) and $z\T z=k-1$, and the fourth uses Eq.~(\ref{Escalar1}). Combining the four blocks gives
\begin{equation}
 \Delta=(k-q-1)d_ud_v
 \begin{pmatrix}pp\T&pz\T\\zp\T&zz\T\end{pmatrix}
 =(k-q-1)d_ud_vhh\T.\label{EMres}
\end{equation}

Note that Eq.~(\ref{EMres}) holds for both $k=q$ and $k=q+1$.

For $k=q$ we regard the subtree rooted at this vertex as a branch of its parent. It has $1+\sum_i\nu_i$ vertices, where $\nu_i$ counts the vertices in branch $i$. Primes denote quantities for this new branch. By Eq.~(\ref{join}), $p'=h/\sqrt q$, $C'_t=t^2\widetilde B_t$ and $F'_t=t^{-2}\widetilde W_t$, so $(P'_t)_{xx}=F'_t(a,x)=t^{-2}(G_t)_{xx}$.

We first verify
\begin{equation*}
 \begin{gathered}
 (p')\T p'=1,\qquad (A'_t)\T=A'_t,\qquad A'_1=I,\\
 A'_tp'=p',\qquad A'_uA'_v=A'_w.
 \end{gathered}
 \tag{\ref*{EA}$'$}\label{EAprime}
\end{equation*}
Since $h\T h=\sum_i p_i\T p_i=q$, $(p')\T p'=1$. Put $\Pi=p'(p')\T$. By Eq.~(\ref{EA}), $A_t^{(i)}p_i=p_i$. Hence $A_t^\oplus p'=p'$ and $A_t^\oplus\Pi=\Pi A_t^\oplus=\Pi$ by symmetry. Using $hh\T=q\Pi$ and $(qt^2-1)d_t=1-t^2$, we get
\begin{align*}
 A'_t&=C'_t-d_t\Pi=t^2(A_t^\oplus+d_thh\T)-d_t\Pi\\
 &=t^2A_t^\oplus+(1-t^2)\Pi.
\end{align*}
It follows that $(A'_t)\T=A'_t$, $A'_1=I$ and $A'_tp'=p'$.
By Eq.~(\ref{EA}) for the $q$ branches, $A_u^\oplus A_v^\oplus=A_w^\oplus$.
Using $\Pi^2=\Pi$, we obtain
\begin{align*}
 A'_uA'_v
 &=w^2A_u^\oplus A_v^\oplus\\
 &\quad+[u^2(1-v^2)+(1-u^2)v^2+(1-u^2)(1-v^2)]\Pi\\
 &=w^2A_w^\oplus+(1-w^2)\Pi=A'_w.
\end{align*}
This proves Eq.~(\ref{EAprime}). We next verify
\begin{equation*}
 (p')\T P'_wp'=1+qd_w.
 \tag{\ref*{E1}$'$}\label{E1prime}
\end{equation*}
Since $h\T G_wh=p\T P_wp+z\T z$, Eq.~(\ref{E1}) and $z\T z=q-1$ give
\begin{align*}
 (p')\T P'_wp'
 &=\frac{1}{qw^2}h\T G_wh=\frac{1+qd_w+q-1}{qw^2}\\
 &=\frac{1+d_w}{w^2}=1+qd_w,
\end{align*}
which proves Eq.~(\ref{E1prime}). We next prove
\begin{equation*}
 d_u C'_vP'_wp'+d_v(1+qd_u)p'=d_wP'_up'.
 \tag{\ref*{E2}$'$}\label{E2prime}
\end{equation*}
We use $C'_v=v^2\widetilde B_v$ and $P'_w=w^{-2}G_w$ to write
$d_uC'_vP'_wp'=\frac{d_u}{u^2\sqrt q}\widetilde B_vG_wh.$
By Eq.~(\ref{EMblock}),
\[
 d_u\widetilde B_vG_wh
 =d_u\begin{pmatrix}
 C_v&d_vpz\T\\
 d_vzp\T&R_v+d_vzz\T
 \end{pmatrix}
 \binom{P_wp}{z}.
\]

For the upper block we obtain
\begin{align*}
 &d_u C_vP_wp+d_ud_vp(z\T z)=d_u C_vP_wp+(q-1)d_ud_vp\\
 &\quad=d_wP_up-d_v(1+qd_u)p+(q-1)d_ud_vp\\
 &\quad=d_wP_up-d_v(1+d_u)p,
\end{align*}
using $z\T z=q-1$ and Eq.~(\ref{E2}) for the first branch. For the lower block, $R_vz=z$, Eq.~(\ref{E1}) and $z\T z=q-1$ give
\begin{align*}
 &d_u[d_vzp\T P_wp+(R_v+d_vzz\T)z]\\
 &\quad=d_u[d_v(p\T P_wp)+1+d_vz\T z]z\\
 &\quad=d_u[d_v(1+qd_w)+1+(q-1)d_v]z\\
 &\quad=[d_u+(q+qd_w)d_ud_v]z=[d_w-d_v(1+d_u)]z,
\end{align*}
where the last equality follows from Eq.~(\ref{Escalar1}). Combining the two blocks, we obtain
\begin{align*}
 d_u\widetilde B_vG_wh
 &=\binom{d_wP_up-d_v(1+d_u)p}
         {d_wz-d_v(1+d_u)z}\\
 &=d_wG_uh-d_v(1+d_u)h.
\end{align*}
Dividing by $u^2\sqrt q$ and using $P'_u=u^{-2}G_u$ and $p'=h/\sqrt q$, we obtain
\begin{align*}
 d_u C'_vP'_wp'
 &=\frac{1}{u^2\sqrt q}
 [d_wG_uh-d_v(1+d_u)h]\\
 &=d_wP'_up'-d_v\frac{1+d_u}{u^2}p'\\
 &=d_wP'_up'-d_v(1+qd_u)p',
\end{align*}
where we used $(1+d_u)/u^2=1+qd_u$ in the last equality. This proves Eq.~(\ref{E2prime}).

It remains to prove
\begin{equation*}
 C'_vP'_wC'_u+qd_ud_vp'(p')\T=P'_uC'_wP'_v.
 \tag{\ref*{E3}$'$}\label{E3prime}
\end{equation*}
Substituting $C'_t=t^2\widetilde B_t$ and $P'_t=t^{-2}G_t$ and using $w=uv$, we obtain
\begin{align*}
 C'_vP'_wC'_u
 &=\frac{v^2u^2}{w^2}\widetilde B_vG_w\widetilde B_u
 =\widetilde B_vG_w\widetilde B_u,\\
 P'_uC'_wP'_v
 &=\frac{w^2}{u^2v^2}G_u\widetilde B_wG_v
 =G_u\widetilde B_wG_v.
\end{align*}
By Eq.~(\ref{EMres}) with $k=q$ and $h=\sqrt q\,p'$,
\[
 C'_vP'_wC'_u-P'_uC'_wP'_v=\Delta=-d_ud_vhh\T=-qd_ud_vp'(p')\T.
\]
This proves Eq.~(\ref{E3prime}) and completes the induction. The argument applies to every $a$ since the branch containing $a$ can always be numbered first.

At the root, all $q+1$ branches now satisfy Eqs.~(\ref{E1})--(\ref{EA}). Thus Eq.~(\ref{EMres}) gives $\Delta=0$. Since $\widetilde B_t=B_t^{\rm r}$ and $G_t=G_t^{\rm r}$, we obtain
$B_v^{\rm r}G_w^{\rm r}B_u^{\rm r} =G_u^{\rm r}B_w^{\rm r}G_v^{\rm r}.$
By Eq.~(\ref{STRentries}), the star--triangle relation
holds for the rooted weights.
This completes the proof of Eq.~(\ref{STR}).

\setlength{\abovedisplayskip}{6.5pt plus 2pt minus 3pt}
\setlength{\belowdisplayskip}{6.5pt plus 2pt minus 3pt}

\section{Inversion relations and commutativity of the transfer matrices}\label{app:inverse}
From Eqs.~(\ref{W}) and (\ref{UV}), we have $W_t(x,y)W_{1/t}(x,y)=1$. To derive the inversion relation for $B_t$, we set $u=1/t$ and $v=t$ in Eq.~(\ref{STR}). We use Eq.~(\ref{STR}) as an identity of rational functions, taking the limit at $uv=1$. Since $W_1(a,x)=1$ and $B_1(b,c)=\delta_{bc}$, we obtain
\begin{align*}
 \sum_x B_t(b,x)B_{1/t}(x,c)
 &=W_{1/t}(a,b)\delta_{bc}W_t(a,c)\\
 &=W_{1/t}(a,b)W_t(a,b)\delta_{bc} =\delta_{bc}.
\end{align*}
Thus $B_tB_{1/t}=I$.

We next show that the transfer matrices commute. By periodicity, we have
\[
 (T_uT_v)_{\boldsymbol x,\boldsymbol y}
 =\prod_{j=1}^L\mathcal L_{u,v}(x_j,y_j,y_{j+1},x_{j-1}),
\]
where
\begin{align*}
 \mathcal L_{u,v}(a,b,c,d)
 &=\sum_e B_u(a,e)W_u(d,e)\\
 &\qquad\times B_v(e,b)W_v(e,c).
\end{align*}
Putting $r=u/v$ and applying Eq.~(\ref{STR}) twice, we obtain
\begin{align*}
 &W_r(a,c)\mathcal L_{u,v}(a,b,c,d)\\
 &=\sum_z B_v(a,z)W_u(c,z)\\
 &\quad\times\sum_e B_r(z,e)W_u(d,e)B_v(e,b)\\
 &=W_r(d,b)\sum_z B_v(a,z)W_v(d,z)\\
 &\qquad\times B_u(z,b)W_u(z,c)\\
 &=W_r(d,b)\mathcal L_{v,u}(a,b,c,d).
\end{align*}
Since
\[
 \prod_{j=1}^L W_r(x_j,y_{j+1})
 =\prod_{j=1}^L W_r(x_{j-1},y_j),
\]
we have $T_uT_v=T_vT_u$ for generic $u,v$. By rational continuation the equality holds wherever both transfer matrices are defined.

\section{Conservation of the energy current}\label{app:current}
As in the main text, we write $F(s)=F_{e^{-s}}$ for $F=T,B,W$. We calculate the second logarithmic derivative
\[
 Q_2=\left.\frac{d^2}{ds^2}\log T(s)\right|_{s=0}
 =T''(0)-T'(0)^2.
\]
To differentiate the vertical and horizontal weights separately, we introduce two variables $s_1,s_2$ in Eq.~(\ref{transfer}) and define
\[
 \widetilde T(s_1,s_2)_{\boldsymbol x,\boldsymbol y}
 =\prod_{j=1}^L B(s_1)_{x_jy_j}W(s_2)_{x_jy_{j+1}}.
\]
We have $T(s)=\widetilde T(s,s)$. Let $\mathcal B(s)=\widetilde T(s,0),\qquad \mathcal W(s)=\widetilde T(0,s)$. Since $B(0)=I$ and $W(0)_{xy}=1$, we have
\begin{align*}
 \mathcal B(s)&=B(s)^{\otimes L},\\
 \mathcal W(s)|\boldsymbol x\rangle
 &=\left[\prod_{j=1}^L W(s)_{x_jx_{j+1}}\right]|\boldsymbol x\rangle.
\end{align*}
The inversion relations in Appendix~\ref{app:inverse} give
\[
 \mathcal B(s)\mathcal B(-s)=\mathcal W(s)\mathcal W(-s)=I.
\]
Differentiating the first relation twice, we obtain
\begin{align*}
 &\mathcal B''(s)\mathcal B(-s)-2\mathcal B'(s)\mathcal B'(-s)
 +\mathcal B(s)\mathcal B''(-s)=0.
\end{align*}
Setting $s=0$ and using $\mathcal B(0)=I$, we get $2\mathcal B''(0)-2\mathcal B'(0)^2=0$. The same calculation for $\mathcal W$ gives
$2\mathcal W''(0)-2\mathcal W'(0)^2=0$. Hence
\[
 \mathcal B''(0)=\mathcal B'(0)^2,\qquad
 \mathcal W''(0)=\mathcal W'(0)^2.
\]

Differentiating $T(s)=\widetilde T(s,s)$, we find
\begin{align*}
 T'(0)&=\left.(\partial_{s_1}+\partial_{s_2})
 \widetilde T(s_1,s_2)\right|_{s_1=s_2=0}\\
 &=\mathcal B'(0)+\mathcal W'(0),\\
 T''(0)&=\left.(\partial_{s_1}+\partial_{s_2})^2
 \widetilde T(s_1,s_2)\right|_{s_1=s_2=0}\\
 &=\mathcal B''(0)+\mathcal W''(0)+M,
\end{align*}
where
\[
 M=2\left.\frac{\partial^2\widetilde T(s_1,s_2)}
 {\partial s_1\partial s_2}\right|_{s_1=s_2=0}.
\]
It follows that
\begin{align*}
 Q_2&=\mathcal B''(0)+\mathcal W''(0)+M -\bigl(\mathcal B'(0)+\mathcal W'(0)\bigr)^2\\
 &=M-\mathcal B'(0)\mathcal W'(0)-\mathcal W'(0)\mathcal B'(0).
\end{align*}

We calculate the matrix elements of $M$. Differentiating $\widetilde T(s_1,s_2)$ with respect to $s_2$ and using $W(0)_{ab}=1$, we have
\begin{align*}
 \left.\frac{\partial}{\partial s_2}
 \widetilde T(s_1,s_2)_{\boldsymbol x,\boldsymbol y}\right|_{s_2=0}
 &\quad=\prod_{j=1}^L B(s_1)_{x_jy_j}
 \sum_{k=1}^L W'_{x_ky_{k+1}}\\
 &\quad=\mathcal B(s_1)_{\boldsymbol x,\boldsymbol y}
 \sum_{k=1}^L W'_{x_ky_{k+1}},
\end{align*}
where $W'_{ab}=W'(0)_{ab}$. Differentiating this expression with respect to $s_1$ at $s_1=0$, we obtain
\[
 M_{\boldsymbol x,\boldsymbol y}
 =2\mathcal B'(0)_{\boldsymbol x,\boldsymbol y}
 \sum_{k=1}^L W'_{x_ky_{k+1}}.
\]
On the other hand, since
\[
 \mathcal W'(0)_{\boldsymbol x,\boldsymbol y}
 =\delta_{\boldsymbol x,\boldsymbol y}\sum_{k=1}^L W'_{x_kx_{k+1}},
\]
we have
\begin{align*}
 (\mathcal B'(0)\mathcal W'(0))_{\boldsymbol x,\boldsymbol y}
 &=\sum_{\boldsymbol z}
 \mathcal B'(0)_{\boldsymbol x,\boldsymbol z}
 \mathcal W'(0)_{\boldsymbol z,\boldsymbol y}\\
 &=\mathcal B'(0)_{\boldsymbol x,\boldsymbol y}
 \sum_{k=1}^L W'_{y_ky_{k+1}},
\end{align*}
and
\begin{align*}
 (\mathcal W'(0)\mathcal B'(0))_{\boldsymbol x,\boldsymbol y}
 &=\sum_{\boldsymbol z}
 \mathcal W'(0)_{\boldsymbol x,\boldsymbol z}
 \mathcal B'(0)_{\boldsymbol z,\boldsymbol y}\\
 &=\mathcal B'(0)_{\boldsymbol x,\boldsymbol y}
 \sum_{k=1}^L W'_{x_kx_{k+1}}.
\end{align*}
Substituting these expressions into $Q_2$, we get
\begin{align*}
 &(Q_2)_{\boldsymbol x,\boldsymbol y}\\
 &=\mathcal B'(0)_{\boldsymbol x,\boldsymbol y}
 \sum_{k=1}^L\bigl(2W'_{x_ky_{k+1}}
 -W'_{x_kx_{k+1}}-W'_{y_ky_{k+1}}\bigr).
\end{align*}
For $\boldsymbol x=\boldsymbol y$, each summand vanishes. Moreover, differentiating $\mathcal B(s)=B(s)^{\otimes L}$, we have
\[
 \mathcal B'(0)_{\boldsymbol x,\boldsymbol y}
 =\sum_{j=1}^L B'(0)_{x_jy_j}
 \prod_{k\ne j}\delta_{x_k,y_k}.
\]
Hence $(Q_2)_{\boldsymbol x,\boldsymbol y}=0$ if $\boldsymbol x$ and $\boldsymbol y$ differ at two or more sites.

Suppose that $\boldsymbol x$ and $\boldsymbol y$ differ only at site $j$. Put
\[
\begin{gathered}
 x_j=x,\qquad y_j=y,\qquad x\ne y,\\
 x_{j-1}=y_{j-1}=l,\qquad x_{j+1}=y_{j+1}=r.
\end{gathered}
\]
Then $\mathcal B'(0)_{\boldsymbol x,\boldsymbol y}=B'(0)_{xy}=K_{xy}$. For $k\ne j-1,j$, we have $x_k=y_k$ and $x_{k+1}=y_{k+1}$, so that the corresponding summand vanishes. For $k=j-1$ and $k=j$, we have, respectively (Fig.~\ref{fig:strip}),
\begin{align*}
 2W'_{ly}-W'_{lx}-W'_{ly}&=W'_{ly}-W'_{lx},\\
 2W'_{xr}-W'_{xr}-W'_{yr}&=W'_{xr}-W'_{yr}.
\end{align*}
Using $W'_{ab}=w_0-D_{ab}$, we thus obtain
\begin{align*}
 (Q_2)_{lxr,lyr} &=K_{xy}(W'_{ly}+W'_{xr}-W'_{lx}-W'_{yr})\\
 &=K_{xy}(D_{lx}-D_{ly}+D_{yr}-D_{xr})\\
 &=K_{xy}[a_{xy}(r)-a_{xy}(l)]\\
 &=2\ii\,\langle l,x,r|J_j|l,y,r\rangle,
\end{align*}
where we used Eq.~(\ref{current}) in the last equality and suppressed the spins other than those at $j-1,j,j+1$. Summing over $j$, we have
\[
 Q_2=2\ii\,J.
\]
From Eq.~(\ref{ham}) and the commutativity of the transfer matrices proved in Appendix~\ref{app:inverse}, we obtain
\begin{align*}
 [H,J]&=-\frac{1}{2\ii}[T'(0),Q_2]\\
 &=-\frac{1}{2\ii}[T'(0),T''(0)]=0.
\end{align*}

\section{High-temperature expansion of the thermal Drude weight}\label{app:drude}
For a fixed tree $\mathcal T$, we show that $R_L(\beta)=\frac1L\langle\JJ^2\rangle_\beta$ has a thermodynamic limit $R(\beta)$ analytic at $\beta=0$.
Since $\HH\T=\HH$ and $\JJ\T=-\JJ$, transposition and cyclicity of the trace give
\[
 \operatorname{Tr}(\JJ e^{-\beta\HH})
 =-\operatorname{Tr}(e^{-\beta\HH}\JJ)
 =-\operatorname{Tr}(\JJ e^{-\beta\HH}).
\]
Hence $\langle\JJ\rangle_\beta=0$.
As in Ref.~\cite{ks}, we introduce a parameter $h$ coupled to the energy current and put
\[
 \Phi_L(\beta,h)=\frac1L\log\left[
 \frac1{N^L}\operatorname{Tr}e^{-\beta\HH+h\JJ}\right].
\]
We choose the branch with $\Phi_L(0,0)=0$. Since $[\HH,\JJ]=0$, we have $e^{-\beta\HH+h\JJ}=e^{-\beta\HH}e^{h\JJ}$. Differentiating with respect to $h$ and setting $h=0$, we obtain
\begin{align*}
 \partial_h\Phi_L(\beta,0)&=\frac1L\langle\JJ\rangle_\beta=0,\\
 \partial_h^2\Phi_L(\beta,0)
 &=\frac1L\left(\langle\JJ^2\rangle_\beta
 -\langle\JJ\rangle_\beta^2\right)=R_L(\beta).
\end{align*}

To justify taking the limit under the derivative, we write
\begin{align*}
 -\beta\HH+h\JJ&=\sum_{j=1}^L A_j,\\
 A_j&=-\frac{\beta}{\sigma_H}(e_j-\bar e I)
       +\frac{h}{\sigma_H^2}J_j .
\end{align*}
Each $A_j$ acts on $X_j=\{j-1,j,j+1\}$, with indices taken modulo $L$. For complex $\beta,h$ we have
\begin{align*}
 \|A_j\|&\le\frac{|\beta|}{\sigma_H}\|e_j-\bar e I\|
 +\frac{|h|}{\sigma_H^2}\|J_j\|\\
 &\le C_N(|\beta|+|h|),
\end{align*}
where $C_N$ is independent of $L$.

We use Corollary~33 of Ref.~\cite{nguyen} for periodic boundary conditions. The interaction defined by $-A_j$ on $X_j$ is translation invariant and of finite range. We set the inverse temperature in Ref.~\cite{nguyen} equal to one.

To check Eq.~(111) of Ref.~\cite{nguyen}, let $\zeta(X_j)=\zeta$ for all $j$. Since the sets containing a site $y$ are $X_{y-1}$, $X_y$ and $X_{y+1}$, we have $\sum_{X_j\ni y}\zeta(X_j)=3\zeta$.
Using $|X_j|=3$, the condition becomes
\[
 e^{\|A_j\|}-1\le\zeta\exp(-2\cdot3\cdot3\zeta)=\zeta e^{-18\zeta}.
\]
The right-hand side takes its maximum at $\zeta=1/18$. It therefore suffices to have
\[
 e^{C_N(|\beta|+|h|)}-1\le\frac1{18e},
\]
which holds for sufficiently small $|\beta|+|h|$, independently of $L$.

By Corollary~33, $\Phi_L$ converges locally uniformly to a function $\Phi$ analytic in $\beta$ and $h$ near $(0,0)$. By Cauchy's integral formula in $h$,
\begin{align*}
 R(\beta)&=\lim_{L\to\infty}\partial_h^2\Phi_L(\beta,0) =\partial_h^2\Phi(\beta,0).
\end{align*}
Thus $R(\beta)$ is analytic at $\beta=0$. Since $\JJ=J/\sigma_H^2$, Eq.~(\ref{trace}) gives
\begin{align*}
 R(0)&=\lim_{L\to\infty}\frac{\langle\JJ^2\rangle_0}{L} =\frac1{\sigma_H^4}\lim_{L\to\infty}
 \frac{\langle J^2\rangle_0}{L}
 =\frac{\sigma_J^2}{\sigma_H^4}.
\end{align*}
Substituting $R(\beta)=R(0)+O(\beta)$ into Eq.~(\ref{defR}), we find
\[
 D_{\rm th}(\beta)=\frac{\beta^2\sigma_J^2}{2\sigma_H^4}
 +O(\beta^3).
\]
The radius of convergence may depend on $\mathcal T$.

\section{Joint spectrum for balanced trees}\label{app:spectrum}
Let $\mathcal T$ be a balanced tree with $j_x=m$ for all $x\in X_{\mathcal T}$. We have $N=2(q+1)q^m$. To derive Eq.~(\ref{bare}), we consider the two $N\times N$ matrices
\[
 \mathcal D=(D_{xy}),\qquad
 \mathcal L=(\kappa_q\delta_{xy}-K_{xy}^2).
\]

\emph{Simultaneous eigenvectors.---}Let $\mathbf 1=\sum_{x\in X_{\mathcal T}}|x\rangle$. Since $g(x)=\bar e$ for all $x$, we have
\[
 (\mathcal D\mathbf 1)_x=\sum_y D_{xy}=Ng(x)=N\bar e.
\]
From Eq.~(\ref{strength}), we also have
\[
 (\mathcal L\mathbf 1)_x=\kappa_q-\sum_y K_{xy}^2=0.
\]

For each pair $x,\bar x$, consider the vector $|x\rangle-|\bar x\rangle$. Since $\pi(x)=\pi(\bar x)$, Eq.~(\ref{kd}) gives $D_{zx}=D_{z\bar x},\qquad K_{zx}=K_{z\bar x} \quad(z\ne x,\bar x)$. Using $D_{xx}=K_{xx}=0$ and Eq.~(\ref{pairkd}), we obtain
\begin{align*}
 \mathcal D(|x\rangle-|\bar x\rangle)
 &=-D_{\rm p}(|x\rangle-|\bar x\rangle),\\
 \mathcal L(|x\rangle-|\bar x\rangle)
 &=\lambda_{\rm p}(|x\rangle-|\bar x\rangle),
\end{align*}
where $D_{\rm p}=\frac{4\sqrt q}{q-1},\qquad \lambda_{\rm p}=\kappa_q+K_{x\bar x}^2$.

We next construct $k_j-1$ simultaneous eigenvectors for each vertex at depth $j$, where
\[
 k_j=\begin{cases}
 q+1&j=0,\\
 q&1\le j\le m
 \end{cases}
\]
is the number of child branches. Fix such a vertex and let $C_1,\ldots,C_{k_j}$ denote the sets of spin states in its child branches. Each branch contains $q^{m-j}$ pairs, so that $|C_\alpha|=2q^{m-j}\equiv s_j$. In particular, for $j=m$, each $C_\alpha$ consists of a single pair.

For $1\le\alpha<k_j$, we define
\begin{align*}
 f_\alpha&=\mathbf 1_{C_\alpha}-\mathbf 1_{C_{k_j}},\\
 \mathbf 1_{C_\alpha}&=\sum_{x\in C_\alpha}|x\rangle.
\end{align*}
Let $P=\mathcal D$ or $\mathcal L$. We show that $f_\alpha$ is an eigenvector of $P$. We have
\[
 (Pf_\alpha)_x=\sum_{y\in C_\alpha}P_{xy}
             -\sum_{y\in C_{k_j}}P_{xy}.
\]
For $x\in C_\alpha$, put $S_j(P)=\sum_{y\in C_\alpha}P_{xy}$. All the child branches at depth $j$ are isomorphic, and the number of spin states at each distance from $x$ within $C_\alpha$ is independent of $x$. Hence $S_j(P)$ is independent of $x$ and $\alpha$.

For $x$ and $y$ in distinct child branches of the fixed vertex, we have $d(x,y)=2(m-j)$. By Eq.~(\ref{kd}), $P_{xy}$ depends only on $j$ in this case. We denote this value by $b_j(P)$.

For $x\in C_\alpha$, we thus obtain
\begin{align*}
 (Pf_\alpha)_x
 &=\sum_{y\in C_\alpha}P_{xy}-\sum_{y\in C_{k_j}}P_{xy}
 =S_j(P)-s_jb_j(P).
\end{align*}
For $x\in C_{k_j}$, interchanging the two branches gives $(Pf_\alpha)_x=s_jb_j(P)-S_j(P)$. If $x\notin C_\alpha\cup C_{k_j}$, the distance $d(x,y)$ is the same for all $y\in C_\alpha\cup C_{k_j}$. Since the two branches contain the same number of spin states, we have
\[
 \sum_{y\in C_\alpha}P_{xy}=\sum_{y\in C_{k_j}}P_{xy}.
\]
Thus
\[
 Pf_\alpha=\mu_j(P)f_\alpha,\qquad
 \mu_j(P)=S_j(P)-s_jb_j(P).
\]

To check the linear independence of the $k_j-1$ vectors at a fixed vertex, suppose that $\sum_{\alpha=1}^{k_j-1}c_\alpha f_\alpha=0$. Taking the component at $x\in C_\gamma$, $1\le\gamma<k_j$, we get $\sum_{\alpha=1}^{k_j-1}c_\alpha f_\alpha(x)=c_\gamma=0$.

Next, let $f$ and $g$ be two vectors constructed at distinct vertices. If their supports intersect, one of the vertices is a descendant of the other. Suppose that the vertex corresponding to $g$ is a descendant of the one corresponding to $f$. Then $f$ is constant on the support of $g$. Denoting this constant by $c$, we have $\langle f,g\rangle=c\sum_x g(x)=0$. The same equality clearly holds if the supports are disjoint. Moreover, since $\sum_x f_\alpha(x)=0,\qquad f_\alpha(x)=f_\alpha(\bar x)$, each $f_\alpha$ is orthogonal to $\mathbf 1$ and to all the vectors $|x\rangle-|\bar x\rangle$.

There are $(q+1)q^{j-1}$ vertices at depth $j\ge1$, each of which gives $q-1$ linearly independent eigenvectors. The root gives $q$ eigenvectors. Hence the number of eigenvectors obtained at depth $j$ is
\[
 M_0=q,\qquad M_j=(q+1)q^{j-1}(q-1)\quad(1\le j\le m).
\]
Together with $\mathbf 1$ and the $N/2$ vectors $|x\rangle-|\bar x\rangle$, we have
\begin{align*}
 1+\frac N2+\sum_{j=0}^m M_j
 &=1+\frac N2+q+(q+1)(q-1)\sum_{j=1}^m q^{j-1}\\
 &=1+\frac N2+q+(q+1)(q^m-1) =N.
\end{align*}
We have thus obtained a basis of simultaneous eigenvectors of $\mathcal D$ and $\mathcal L$.

\emph{Calculation of the eigenvalues.---}We first derive a recurrence relation for $\mu_j(P)$, where $P=\mathcal D$ or $\mathcal L$.

For $0\le j<m$, each child branch of a vertex at depth $j$ contains a vertex at depth $j+1$ with $q$ child branches. Let $C_{\alpha,1},\ldots,C_{\alpha,q}$ denote the sets of spin states in these $q$ branches. We have
\[
 C_\alpha=\bigcup_{\gamma=1}^q C_{\alpha,\gamma},
 \qquad |C_{\alpha,\gamma}|=s_{j+1}.
\]
Suppose that $x\in C_{\alpha,1}$. Then
\begin{align*}
 S_j(P)&=\sum_{y\in C_\alpha}P_{xy}
 =\sum_{y\in C_{\alpha,1}}P_{xy}
 +\sum_{\gamma=2}^q\sum_{y\in C_{\alpha,\gamma}}P_{xy}.
\end{align*}
The first sum is $S_{j+1}(P)$. For $y\in C_{\alpha,\gamma}$ with $\gamma\ne1$, we have $P_{xy}=b_{j+1}(P)$. Hence
\[
 S_j(P)=S_{j+1}(P)+(q-1)s_{j+1}b_{j+1}(P).
\]
Using this relation and $s_j=qs_{j+1}$, we obtain
\begin{align*}
 &\mu_j(P)-\mu_{j+1}(P)\\
 &=S_j(P)-s_jb_j(P) -S_{j+1}(P)+s_{j+1}b_{j+1}(P)\\
 &=(q-1)s_{j+1}b_{j+1}(P) -s_jb_j(P)+s_{j+1}b_{j+1}(P)\\
 &=qs_{j+1}b_{j+1}(P)-s_jb_j(P)\\
 &=s_j[b_{j+1}(P)-b_j(P)].
\end{align*}
We now calculate $\mu_j(\mathcal D)=-\Delta_j,\qquad \mu_j(\mathcal L)=\lambda_j$. For $\mathcal D$, we have from Eq.~(\ref{kd}) $b_j(\mathcal D)=2(m-j)+w_0$. Substituting this expression into the recurrence relation, we get
\begin{align*}
 \Delta_j-\Delta_{j+1}
 &=s_j[b_j(\mathcal D)-b_{j+1}(\mathcal D)]\\
 &=s_j[2(m-j)-2(m-j-1)] =2s_j.
\end{align*}
At depth $m$, each $C_\alpha$ consists of a pair $x,\bar x$. Thus $S_m(\mathcal D)=D_{xx}+D_{x\bar x}=D_{\rm p}$. Since $s_m=2$ and $b_m(\mathcal D)=w_0$, we have
\begin{align*}
 \Delta_m&=s_mb_m(\mathcal D)-S_m(\mathcal D) =2w_0-D_{\rm p}\\
 &=\frac{4(q+\sqrt q)}{q-1}-\frac{4\sqrt q}{q-1} =\frac{4q}{q-1}.
\end{align*}
We therefore obtain
\begin{align*}
 \Delta_j&=\Delta_m+2\sum_{i=j}^{m-1}s_i\\
 &=\frac{4q}{q-1}+4\sum_{i=j}^{m-1}q^{m-i}\\
 &=\frac{4q}{q-1}+\frac{4q(q^{m-j}-1)}{q-1} =\frac{4q^{m-j+1}}{q-1}.
\end{align*}

For $\mathcal L$, Eq.~(\ref{kd}) gives $b_j(\mathcal L)=-\frac{q^{-2(m-j)}}{(q-1)^2}$. Using $s_j=2q^{m-j}$, we get
\begin{align*}
 \lambda_j-\lambda_{j+1}
 &=s_j[b_{j+1}(\mathcal L)-b_j(\mathcal L)]\\
 &=\frac{2q^{m-j}}{(q-1)^2}
 \left[q^{-2(m-j)}-q^{-2(m-j-1)}\right]\\
 &=\frac{2q^{m-j}}{(q-1)^2}(1-q^2)q^{-2(m-j)}\\
 &=-\frac{2(q+1)q^{j-m}}{q-1}.
\end{align*}
To calculate $\lambda_0$, we use $\mathcal L\mathbf 1=0$. Let $C_1,\ldots,C_{q+1}$ be the sets of spin states in the $q+1$ branches at the root. For $x\in C_1$, we have
\begin{align*}
 0&=\sum_y\mathcal L_{xy} =\sum_{y\in C_1}\mathcal L_{xy}
 +\sum_{\gamma=2}^{q+1}\sum_{y\in C_\gamma}\mathcal L_{xy}\\
 &=S_0(\mathcal L)+qs_0b_0(\mathcal L).
\end{align*}
It follows that
\begin{align*}
 \lambda_0&=S_0(\mathcal L)-s_0b_0(\mathcal L) =-(q+1)s_0b_0(\mathcal L)\\
 &=(q+1)2q^m\frac{q^{-2m}}{(q-1)^2} =\frac{2(q+1)q^{-m}}{(q-1)^2}.
\end{align*}
We thus obtain
\begin{align*}
 \lambda_j&=\lambda_0+\sum_{i=0}^{j-1}(\lambda_{i+1}-\lambda_i)\\
 &=\frac{2(q+1)q^{-m}}{(q-1)^2}
 +\frac{2(q+1)}{q-1}\sum_{i=0}^{j-1}q^{i-m}\\
 &=\frac{2(q+1)q^{-m}}{(q-1)^2}
 \left[1+(q-1)\frac{q^j-1}{q-1}\right] =\frac{2(q+1)q^{j-m}}{(q-1)^2}.
\end{align*}

\emph{Evaluation of the traces.---}We use the simultaneous eigenvalues obtained above to calculate
\begin{align*}
 \sigma_{H,\rm B}^2
 &=\kappa_q+\frac1{N^2}\operatorname{Tr}\mathcal D^2-\bar e^2,\\
 \sigma_{J,\rm B}^2
 &=\frac1{N^2}\operatorname{Tr}(\mathcal L\mathcal D^2).
\end{align*}
We first consider $\sigma_{H,\rm B}^2$. Since the eigenvalues of $\mathcal D$ are $N\bar e$, $-D_{\rm p}$ and $-\Delta_j$ with multiplicities $1$, $N/2$ and $M_j$, respectively, we have
\[
 \operatorname{Tr}\mathcal D^2
 =(N\bar e)^2+\frac N2D_{\rm p}^2+\sum_{j=0}^m M_j\Delta_j^2.
\]
Using $M_0=q$, we obtain
\begin{align*}
 \sigma_{H,\rm B}^2-\kappa_q
 &=\frac1{N^2}\operatorname{Tr}\mathcal D^2-\bar e^2\\
 &=\frac{D_{\rm p}^2}{2N}+\frac{q\Delta_0^2}{N^2}
 +\sum_{j=1}^m\frac{M_j\Delta_j^2}{N^2}.
\end{align*}
Substituting $N=2(q+1)q^m$, we have
\begin{align*}
 \frac{D_{\rm p}^2}{2N}
 &=\frac1{4(q+1)q^m}\frac{16q}{(q-1)^2} =\frac{4q^{1-m}}{(q+1)(q-1)^2},\\
 \frac{q\Delta_0^2}{N^2}
 &=\frac{q}{4(q+1)^2q^{2m}}\frac{16q^{2m+2}}{(q-1)^2} =\frac{4q^3}{(q^2-1)^2}.
\end{align*}
For $1\le j\le m$, we have
\begin{align*}
 \frac{M_j\Delta_j^2}{N^2}
 &=\frac{(q+1)q^{j-1}(q-1)}{4(q+1)^2q^{2m}} \frac{16q^{2m-2j+2}}{(q-1)^2}\\
 &=\frac{4q}{q^2-1}q^{-j}.
\end{align*}
Hence
\begin{align*}
 \sum_{j=1}^m\frac{M_j\Delta_j^2}{N^2}
 &=\frac{4q}{q^2-1}\sum_{j=1}^m q^{-j}\\
 &=\frac{4q}{q^2-1}\frac{1-q^{-m}}{q-1} =\frac{4q(1-q^{-m})}{(q+1)(q-1)^2}.
\end{align*}
The term proportional to $q^{-m}$ cancels $D_{\rm p}^2/(2N)$. We thus obtain
\begin{align*}
 \sigma_{H,\rm B}^2-\kappa_q
 &=\frac{4q}{(q+1)(q-1)^2}+\frac{4q^3}{(q^2-1)^2}\\
 &=\frac{4q(q+1)+4q^3}{(q^2-1)^2} =\frac{4q(q^2+q+1)}{(q^2-1)^2}.
\end{align*}

We next calculate $\sigma_{J,\rm B}^2$. Since $\mathcal L\mathbf 1=0$, we have
\[
 \operatorname{Tr}(\mathcal L\mathcal D^2)
 =\frac N2\lambda_{\rm p}D_{\rm p}^2+\sum_{j=0}^m M_j\lambda_j\Delta_j^2.
\]
Dividing both sides by $N$, we get
\begin{align*}
 N\sigma_{J,\rm B}^2
 &=\frac12\lambda_{\rm p}D_{\rm p}^2+\frac qN\lambda_0\Delta_0^2 +\sum_{j=1}^m\frac{M_j}{N}\lambda_j\Delta_j^2.
\end{align*}
Using Eqs.~(\ref{pairkd}) and (\ref{strength}), we have
\begin{align*}
 \lambda_{\rm p}
 &=\kappa_q+K_{x\bar x}^2 =\frac{q^2+10q+1}{4(q-1)^2}+\frac{(q+1)^2}{4(q-1)^2}\\
 &=\frac{q^2+6q+1}{2(q-1)^2}.
\end{align*}
The first two terms are therefore given by
\begin{align*}
 \frac12\lambda_{\rm p}D_{\rm p}^2
 &=\frac{q^2+6q+1}{4(q-1)^2}\frac{16q}{(q-1)^2} =\frac{4q(q^2+6q+1)}{(q-1)^4},\\
 \frac qN\lambda_0\Delta_0^2
 &=\frac{q}{2(q+1)q^m}\frac{2(q+1)q^{-m}}{(q-1)^2} \frac{16q^{2m+2}}{(q-1)^2}\\
 &=\frac{16q^3}{(q-1)^4}.
\end{align*}
For $1\le j\le m$, we use the expression for $M_j\Delta_j^2/N^2$ obtained in the calculation of $\sigma_{H,\rm B}^2$. Since
\begin{align*}
 N\lambda_j
 &=2(q+1)q^m\frac{2(q+1)q^{j-m}}{(q-1)^2} =\frac{4(q+1)^2}{(q-1)^2}q^j,
\end{align*}
we have
\begin{align*}
 \frac{M_j}{N}\lambda_j\Delta_j^2
 &=(N\lambda_j)\frac{M_j\Delta_j^2}{N^2}\\
 &=\frac{4(q+1)^2}{(q-1)^2}q^j\frac{4q}{q^2-1}q^{-j}
 =\frac{16q(q+1)}{(q-1)^3}.
\end{align*}
Thus each of the $m$ terms in the sum gives the same contribution. We obtain
\begin{align*}
 N\sigma_{J,\rm B}^2
 &=\frac{4q(q^2+6q+1)}{(q-1)^4}+\frac{16q^3}{(q-1)^4} +\frac{16mq(q+1)}{(q-1)^3}\\
 &=\frac{4q(5q^2+6q+1)}{(q-1)^4}+\frac{16mq(q+1)}{(q-1)^3}\\
 &=\frac{4q(q+1)}{(q-1)^4}[5q+1+4m(q-1)]\\
 &=A_q[4m(q-1)+5q+1],
\end{align*}
where $A_q=\frac{4q(q+1)}{(q-1)^4}$. This proves Eq.~(\ref{bare}). Since $m=\log_q[N/(2(q+1))]$, the sum over $j=1,\ldots,m$ gives the logarithmic dependence of $N\sigma_{J,\rm B}^2$ on $N$.

\end{document}